\documentclass[aps,prl,bibnotes,twocolumn,preprintnumbers,amsmath,amssymb,superscriptaddress,floatfix]{revtex4-2}

\usepackage[T1]{fontenc}
\usepackage{graphicx}
\usepackage{dcolumn}
\usepackage{bm}
\usepackage{amsthm}
\usepackage{amsmath}
\usepackage{amssymb}
\usepackage{mathtools}
\usepackage[hidelinks]{hyperref}
\hypersetup{
  pdftitle={SO(3)-Covariant Formulation and Identifiability Limits in Powder-Averaged Magnetic Small-Angle Neutron Scattering},
  pdfauthor={Michael P. Adams}
}
\usepackage{url}
\usepackage{xcolor}
\usepackage{comment}

\def\affmpg{Max Planck Institute for the Structure and Dynamics of Matter, Luruper Chaussee~149, D-22761 Hamburg, Germany}
\def\affcfel{Center for Free-Electron Laser Science, Notkestra\ss e~85, D-22607 Hamburg, Germany}

\begin{document}

\title{\texorpdfstring{$\bm{\mathrm{SO}(3)}$}{SO(3)}-Covariant Formulation 
and Identifiability Limits in
Powder-Averaged Magnetic Small-Angle
Neutron Scattering}

\author{Michael P.\ Adams}\email{michael.adams@mpsd.mpg.de}
\affiliation{\affmpg}
\affiliation{\affcfel}

\date{\today}

\begin{abstract}
Magnetic small-angle neutron scattering (SANS) from powders is 
experimentally well established, yet the theoretical foundations 
for rigorous inverse inference remain underdeveloped. Physically 
intuitive interpretations can therefore appear compelling even when 
their underlying assumptions are not identifiable by the data.
In this Letter we formulate a unified forward description of 
powder-averaged magnetic SANS using the most general 
Hermitian jointly $\mathrm{SO}(3)$-covariant magnetic correlation
tensor, parameterized by three spectra, $\Gamma_{\perp}(q)$, 
$\Gamma_{\parallel}(q)$, and $\Gamma_{\times}(q)$. 
The Halpern--Johnson projection retains only 
$\Gamma_{\perp}(q)$ and $\Gamma_{\times}(q)$, which 
determine all ideal purely magnetic SANS observables, 
while orientational averaging can independently map different 
texture ensembles onto the same correlation tensor. The complete forward 
description thereby allows one to distinguish the stages at which information 
is lost and non-identifiability arises.
Motivated by previous micromagnetic SANS studies, we derive the 
closed-form spectra for the sphere-supported affine magnetization 
class and construct distinct orientation distributions and magnetization 
textures with identical magnetic SANS observables. Consequently, even the 
complete set of ideal purely magnetic SANS cross sections cannot determine 
the full magnetic correlation tensor, establish orientational uniformity, 
or uniquely identify the underlying texture without additional model assumptions.
\end{abstract}

\maketitle

{\it Introduction}---
Magnetic small-angle neutron scattering (SANS) is an experimental 
technique for probing nanoscale magnetic correlations in the bulk
\cite{michels2021magnetic,zakutna2020,Bersweiler2023FluxClosure,Borchers2025Nanoflowers,Titov2025SpinDisorder}.
In powders, magnetic SANS cross sections depend jointly on the internal
magnetization textures and their orientational statistics
\cite{Adams2024vortex,Adams2026Landscape}. A predictive
description must therefore connect both to the SANS observables~\cite{Krycka2012,Adams2026NuMagSANS}.
Such forward descriptions have treated surface-disordered, vortex, 
and Dzyaloshinskii--Moriya textures using analytical calculations 
and micromagnetic simulations~\cite{adams2024signature,MetlovMichels2016,Adams2024vortex,Sinaga2024DMI}.
Conversely, agreement with a SANS observable does generally not uniquely establish the
underlying model~\cite{Adams2026ReducedVortex}.

For powder-averaged spin-flip SANS, the distinction between forward
prediction and inverse inference becomes concrete in a familiar angular
law. 
In standard polarization-analysis treatments, component-isotropic
magnetic correlations, with equal Cartesian Fourier-component powers $\langle|\widetilde{M}_i|^2\rangle$ and
vanishing cross-correlations $\langle\widetilde{M}_i\widetilde{M}_j^{\ast}\rangle$, predict
$I_{\mathrm{sf}}^\perp\propto1+\cos^2\theta$ in the perpendicular
scattering geometry, where $\theta$ is the detector-plane azimuth~\cite{Boothroyd2020NeutronScattering,Ehlers2013XYZ}.
Angular dependences consistent with this form have been observed in 
iron-oxide powder experiments at low applied fields and, together with a 
small net magnetization, interpreted as evidence for randomly oriented moments 
and equal Cartesian Fourier-component powers $\langle|\widetilde{M}_i|^2\rangle$ within the respective analyzed \(q\) regimes
~\cite{bender2018dipolar,bender2019supraferromagnetic,honecker2020structure}.
However, the properties inferred in this way are
sufficient to produce this angular law; 
they are not necessary. 
Indeed, a linear-vortex ensemble in
Ref.~\cite{Adams2026Landscape} produces the same
$1+\cos^2\theta$ dependence for an ensemble with an anisotropic
orientation distribution and nonzero mean magnetization. This already invalidates a unique
inverse inference from the angular law alone.

In this Letter, we therefore examine the complete chain of forward mappings from a
body-frame magnetization texture $\mathbf{M}_0$ together with an
orientational probability density $\psi$ to the corresponding
powder-averaged magnetic SANS cross sections $I_{\mathrm M}$:
\begin{align}
\mathbf M_0
\xleftrightarrow{\mathcal{F}} \widetilde{\mathbf{M}}_0
\xleftrightarrow{\mathbf R} \widetilde{\mathbf{M}}
\xrightarrow{\otimes} \widetilde{\boldsymbol\Gamma}
\xrightarrow{\psi} \langle\widetilde{\boldsymbol\Gamma}\rangle_{\psi}
\xrightarrow{\boldsymbol{\Pi}_{\perp}} \langle\widetilde{\mathbf G}\rangle_{\psi}
\xrightarrow{\mathcal{C}} I_{\mathrm M}. \nonumber
\end{align}
This chain begins with the Fourier transform $\widetilde{\mathbf M}_0$ of
$\mathbf M_0$ and its rotation by $\mathbf R$ into the laboratory frame,
giving $\widetilde{\mathbf M}$.
We then construct the magnetic two-point correlation tensor
$\widetilde{\boldsymbol{\Gamma}}$ from the products
$\widetilde{M}_i \widetilde{M}_j^{\ast}$, and average it
over orientations with the density $\psi$ to obtain
$\langle \widetilde{\boldsymbol{\Gamma}}\rangle_{\psi}$.
The Halpern--Johnson projection with the projector $\boldsymbol{\Pi}_{\perp}$ onto the plane perpendicular to the scattering vector $\mathbf{q}$ gives the projected correlation tensor
$\langle\widetilde{\mathbf G}\rangle_{\psi}$, whose contractions $\mathcal{C}$ yield the experimentally
accessible magnetic SANS cross sections $I_{\mathrm M}$.
For a fixed $\mathbf R$, the Fourier-transform $(\mathcal{F})$ and rotation $(\mathbf{R})$ steps are
uniquely invertible; the dyadic construction $(\otimes)$ loses the common Fourier phase,
while orientational averaging ($\psi$) and transverse projection ($\boldsymbol{\Pi}_{\perp}$) 
introduce further, independent noninjectivities.

Within this forward description, we first consider $\psi=1$, the standard
idealization for a powder with uniformly distributed texture orientations;
the resulting $\langle\widetilde{\boldsymbol\Gamma}\rangle_{\psi=1}$ is
jointly $\mathrm{SO}(3)$-covariant without requiring equal Cartesian
Fourier-component powers. Drawing on
correlation-tensor representations developed in isotropic turbulence and
random-field theory
\cite{Robertson1940,Ogura1968,Arad1999SO3,Kurien2003}, we use the general
covariant form of $\langle\widetilde{\boldsymbol\Gamma}\rangle_{\psi=1}$ in terms of
three $q$-dependent spectra, $\Gamma_{\perp}(q)$, $\Gamma_{\parallel}(q)$, and
$\Gamma_{\times}(q)$. 
We give explicit angular integrals that relate these spectra 
to an arbitrary reference texture $\widetilde{\mathbf M}_0$, providing a direct
route from a texture model to the powder-averaged SANS cross sections.
We evaluate these integrals for the affine magnetization model and
demonstrate the distinct noninjectivities using micromagnetically
motivated subcases~\cite{Adams2026ReducedVortex,Adams2026minimal,
Adams2026Landscape,Adams2024vortex}.
Derivations are in the Supplemental Material
(SM)~\cite{SupplementalMaterial}.

{\it Jointly SO(3)-covariant magnetic correlations}---
In the body frame, we consider a magnetization field
$\mathbf M_0(\mathbf r')$, with
$\mathbf r'=\{x',y',z'\}$, and its unitary Fourier transform
$\widetilde{\mathbf M}_0(\mathbf q')$, with
$\mathbf q'=\{q_x',q_y',q_z'\}$.
The corresponding Fourier-space magnetization in the laboratory 
frame is then defined (see SM~\cite{SupplementalMaterial}, Secs.~I and II) by
\begin{equation}
 \widetilde{\mathbf M}(\mathbf q;\mathbf R)
 =\mathbf R\widetilde{\mathbf M}_0(\mathbf R^T\mathbf q),
 \label{eq:rotated-texture}
\end{equation}
where $\mathbf R\in\mathrm{SO}(3)$ is a rotation matrix.
Here $\mathbf q$ is the laboratory-frame scattering vector and
$\mathbf q'=\mathbf R^T\mathbf q$ its body-frame representation.
For an orientational probability density $\psi(\mathbf R)$ relative to the
normalized Haar measure $d\mathbf R$~\cite{Bunge1982Texture,Buroni2023TensorAveraging}, the orientation-averaged magnetic
two-point correlation tensor $\langle\widetilde{\boldsymbol\Gamma}\rangle_\psi=\langle\widetilde{\mathbf M}\otimes
\widetilde{\mathbf M}^{*}\rangle_{\psi}$ is defined
(see SM~\cite{SupplementalMaterial}, Secs.~III and IV) as
\begin{equation}
 \langle\widetilde{\boldsymbol\Gamma}\rangle_\psi(\mathbf q)
 =\int_{\mathrm{SO}(3)}
 \widetilde{\mathbf M}(\mathbf q;\mathbf R)
 \otimes\widetilde{\mathbf M}^{*}(\mathbf q;\mathbf R)
 \,\psi(\mathbf R)\,d\mathbf R.
 \label{eq:gamma-average}
\end{equation}
Here $T$, $*$, and $\otimes$ denote transposition, complex conjugation,
and the dyadic product. The diagonal entries are Cartesian component
powers $\langle|\widetilde{M}_i|^2\rangle_{\psi}$; the off-diagonal 
entries are their cross-correlations $\langle \widetilde{M}_i \widetilde{M}_j^{\ast}\rangle_{\psi}$.
For uniformly distributed orientations, $\psi=1$,
we use the notation $\langle\cdot\rangle_{\psi=1}\equiv\langle\cdot\rangle$.
Invariance of the Haar measure then
implies joint $\mathrm{SO}(3)$ covariance
\begin{equation}
 \langle\widetilde{\boldsymbol\Gamma}\rangle(\mathbf U\mathbf q)
 =\mathbf U\langle\widetilde{\boldsymbol\Gamma}\rangle(\mathbf q)\mathbf U^T,
 \quad \mathbf U\in\mathrm{SO}(3).
 \label{eq:covariance}
\end{equation}
We emphasize that $\psi=1$ is sufficient but not necessary for the joint
$\mathrm{SO}(3)$ covariance in Eq.~\eqref{eq:covariance}.
For $q>0$, the general Hermitian tensor function satisfying this joint
$\mathrm{SO}(3)$ covariance is \cite{Robertson1940,Ogura1968,Arad1999SO3,Kurien2003}
(see also SM~\cite{SupplementalMaterial}, Sec.~V)
\begin{align}
 \langle\widetilde{\boldsymbol\Gamma}\rangle(\mathbf q)
 ={}&\Gamma_{\perp}(q)\boldsymbol\Pi_{\perp}(\hat{\mathbf q})
 +\Gamma_{\parallel}(q)\boldsymbol\Pi_{\parallel}(\hat{\mathbf q})
-i\Gamma_{\times}(q)[\hat{\mathbf q}]_{\times},
 \label{eq:ABC}
\end{align}
At $q=0$, joint covariance together with continuity gives
\begin{align}
\langle\widetilde{\boldsymbol\Gamma}\rangle(\mathbf{0})&=\Gamma_\perp(0) \mathbf{I}_3, &
\Gamma_\perp(0)&=\Gamma_\parallel(0), \; \Gamma_\times(0)=0.
\end{align}
Here $q=|\mathbf{q}|$ and $\hat{\mathbf{q}} = \mathbf{q}/q$ are the norm
and direction of the scattering vector,
$\boldsymbol\Pi_{\parallel}=\hat{\mathbf{q}}\otimes\hat{\mathbf{q}}$ and
$\boldsymbol\Pi_{\perp}=\mathbf I_3-\boldsymbol\Pi_{\parallel}$ are the 
parallel and perpendicular projectors relative to $\mathbf{q}$, where
$\mathbf I_3$ is the identity matrix, and $[\hat{\mathbf q}]_{\times}$
is the skew-symmetric matrix.
The three $q$-dependent magnetic correlation
spectra are explicitly obtained from
$\widetilde{\mathbf M}_0$ as
\begin{align}
 \Gamma_{\perp}(q)
 &=\frac{1}{8\pi}\int_{\mathbb S^2}
 \bigl|\boldsymbol\Pi_{\perp}(\hat{\mathbf q}')
 \widetilde{\mathbf M}_0(q\hat{\mathbf q}')\bigr|^2\,d\Omega',
 \nonumber\\
 \Gamma_{\parallel}(q)
 &=\frac{1}{4\pi}\int_{\mathbb S^2}
 \bigl|\boldsymbol\Pi_{\parallel}(\hat{\mathbf q}')
 \widetilde{\mathbf M}_0(q\hat{\mathbf q}')\bigr|^2
 \,d\Omega',
 \nonumber\\
 \Gamma_{\times}(q)
 &=\frac{1}{8\pi i}\int_{\mathbb S^2}\hat{\mathbf q}'\cdot
 \bigl[\widetilde{\mathbf M}_0(q\hat{\mathbf q}')
 \times\widetilde{\mathbf M}_0^*(q\hat{\mathbf q}')\bigr]d\Omega'.
 \label{eq:ABC-sphere}
\end{align}
Here $d\Omega'$ is the solid-angle element for the body-frame direction
$\hat{\mathbf q}'$. 
All three spectra are real-valued. Positive semidefiniteness of
$\langle\widetilde{\boldsymbol\Gamma}\rangle$ implies
$\Gamma_{\perp}\geq0$, $\Gamma_{\parallel}\geq0$, and
$|\Gamma_{\times}|\leq\Gamma_{\perp}$. 
The chiral spectrum $\Gamma_{\times}$ describes signed antisymmetric
correlations between the transverse Fourier components of $\mathbf M_0$.
If $\langle\widetilde{\boldsymbol\Gamma}\rangle$ is additionally invariant
under spatial inversion, then $\Gamma_{\times}=0$.

{\it From correlations to SANS channels}---
In magnetic SANS, only the Fourier component of the magnetization
perpendicular to the scattering vector $\mathbf{q}$ contributes to the neutron
interaction. This transverse component is represented by the
Halpern--Johnson interaction vector
$\widetilde{\mathbf Q}
=-\boldsymbol\Pi_{\perp}\widetilde{\mathbf M}$
\cite{HalpernJohnson1939,michels2021magnetic}.
We define its orientation-averaged two-point correlation tensor as
$\langle\widetilde{\mathbf G}\rangle_{\psi}
=\langle\widetilde{\mathbf Q}\otimes
\widetilde{\mathbf Q}^{*}\rangle_{\psi}$.
For $\psi=1$, applying this projection to Eq.~\eqref{eq:ABC} gives
(see SM~\cite{SupplementalMaterial}, Sec.~VI)
\begin{align}
 \langle\widetilde{\mathbf G}\rangle
 =\boldsymbol\Pi_{\perp}\langle\widetilde{\boldsymbol\Gamma}\rangle
 \boldsymbol\Pi_{\perp}
=\Gamma_{\perp}(q)\boldsymbol\Pi_{\perp}
 -i\Gamma_{\times}(q)[\hat{\mathbf q}]_{\times}.
 \label{eq:G-average_reduced}
\end{align}
This projection excludes the longitudinal contribution
$\Gamma_{\parallel}(q)\boldsymbol\Pi_{\parallel}$, so that
$\langle\widetilde{\mathbf G}\rangle$ retains only
$\Gamma_{\perp}$ and $\Gamma_{\times}$. 
The polarized and unpolarized orientation-averaged SANS cross sections
are then obtained from contractions of
Eq.~\eqref{eq:G-average_reduced} selected by the neutron spin states
relative to the spin-quantization direction $\hat{\mathbf P}$.
For $\psi=1$, the nuclear--magnetic interference
vanishes after transverse projection
(SM~\cite{SupplementalMaterial}, Sec.~VII).
Including the coherent nuclear contribution $I_{\mathrm N}(q)$
and neglecting spin-incoherent scattering, the cross sections are
\cite{Moon1969PolarizationAnalysis,Boothroyd2020NeutronScattering,
Adams2026NuMagSANS}
\begin{align}
 I^{\pm\mp}(\mathbf{q})
 &=K [1+(\hat{\mathbf q}\cdot\hat{\mathbf P})^2] \Gamma_{\perp}(q)
 \pm2K (\hat{\mathbf q}\cdot\hat{\mathbf P}) \Gamma_{\times}(q),
 \nonumber\\
 I^{\pm\pm}(\mathbf{q})
 &=I_{\mathrm N}(q)+K[1-(\hat{\mathbf q}\cdot\hat{\mathbf P})^2] \Gamma_{\perp}(q),
 \nonumber\\
 I^{\pm}(\mathbf{q})
 &=I_{\mathrm N}(q)+2K\Gamma_{\perp}(q)
 \pm2K(\hat{\mathbf q}\cdot\hat{\mathbf P}) \Gamma_{\times}(q),
 \nonumber\\
 I_{\mathrm{unp}}(\mathbf{q})
 &=I_{\mathrm N}(q)+2K\Gamma_{\perp}(q).
 \label{eq:SANS-channel-map}
\end{align}
Here $K=8\pi^3b_{\mathrm{H}}^2/V$ is a constant prefactor,
$b_{\mathrm{H}}$ is the magnetic scattering-length, and $V$ is the
volume used to normalize the macroscopic cross section. For the
single-sphere model below, $V=V_{\mathrm{s}}$. For longitudinal polarization analysis (POLARIS),
$I^{\sigma\tau}$ denotes the cross section
for incident spin state $\sigma$ and analyzed final spin state $\tau$ relative to
$\hat{\mathbf P}$. Accordingly, $I^{+-}$ and $I^{-+}$ are the spin-flip
channels, whereas $I^{++}$ and $I^{--}$ are the
non-spin-flip channels. Without analysis of the
final spin state, summing over $\tau$ gives the SANSPOL cross sections
$I^\pm$; averaging these gives the unpolarized
cross section $I_{\mathrm{unp}}$. In Eq.~\eqref{eq:SANS-channel-map}, $\mathbf M_0$ enters the magnetic
terms only through $\Gamma_\perp(q)$ and $\Gamma_\times(q)$, whereas the
factors involving $\hat{\mathbf q}\cdot\hat{\mathbf P}$ are fixed by the
scattering and polarization geometry. Because $\Gamma_\parallel(q)$ is
absent, it cannot be reconstructed without additional model assumptions.

In the iron-oxide powder experiments discussed above
~\cite{bender2018dipolar,bender2019supraferromagnetic,
honecker2020structure}
the standard perpendicular SANS geometry was used, with the incident neutron beam
along $\mathbf e_x$ and the spin-quantization direction
$\hat{\mathbf P}=\mathbf e_z$. In the small-angle approximation,
$\hat{\mathbf q}=(0,\sin\theta,\cos\theta)$, where $\theta$ is the
detector azimuth measured from $\mathbf e_z$. For this geometry, the
analyzed mean and half-difference of the two spin-flip cross sections are
\begin{align}
 I_{\mathrm{sf}}^\perp(q,\theta)
 &=\tfrac12\left(I^{+-}+I^{-+}\right)
 =K(1+\cos^2\theta)\Gamma_{\perp}(q),
 \label{eq:perpendicular-powder}
 \\
 I_\chi^\perp(q,\theta)
 &=\tfrac12\left(I^{+-}-I^{-+}\right)
 =2K\Gamma_{\times}(q)\cos\theta.
\end{align}
This shows that the $1 + \cos^2\theta$ law follows from joint covariance alone, 
for any $\Gamma_{\parallel}(q)$. In this scattering geometry, however, the 
Cartesian components of $\langle \widetilde{\boldsymbol{\Gamma}} \rangle(\mathbf{q})$ 
in Eq.~\eqref{eq:ABC} depend on both $q$ and $\theta$ (remaining entries follow from Hermiticity),
\begin{align}
\langle |\widetilde{M}_x|^2 \rangle(q,\theta) &= \Gamma_{\perp}(q),
\nonumber
\\
\langle |\widetilde{M}_y|^2 \rangle(q,\theta) &= \Gamma_{\perp}(q) + (\Gamma_{\parallel}(q)-\Gamma_{\perp}(q)) \sin^2\theta,
\nonumber
\\
\langle |\widetilde{M}_z|^2 \rangle(q,\theta) &= \Gamma_{\perp}(q) + (\Gamma_{\parallel}(q)-\Gamma_{\perp}(q)) \cos^2\theta,
\nonumber
\\
\langle \widetilde{M}_x \widetilde{M}_y^{\ast} \rangle(q,\theta) &= i \Gamma_{\times}(q) \cos\theta,
\nonumber
\\
\langle \widetilde{M}_x \widetilde{M}_z^{\ast} \rangle(q,\theta) &= -i \Gamma_{\times}(q) \sin\theta,
\nonumber
\\
\langle \widetilde{M}_y \widetilde{M}_z^{\ast} \rangle(q,\theta) &=(\Gamma_{\parallel}(q)-\Gamma_{\perp}(q)) \sin\theta\cos\theta.
\end{align}
Equal, purely $q$-dependent Cartesian powers with vanishing
$yz$-cross-correlations, as assumed
in~\cite{bender2018dipolar,bender2019supraferromagnetic,
honecker2020structure}, therefore require
$\Gamma_\perp=\Gamma_\parallel$, a condition that SANS cannot test. 
The analysis of the following affine test class shows how 
special the assumption $\Gamma_\perp=\Gamma_\parallel$ actually is, since it
requires that the first-order contributions satisfy a quadratic equation.

{\it Affine test class}---
We consider the affine magnetization field of
Ref.~\cite{Adams2024vortex},
\begin{equation}
\mathbf M_0(\mathbf r')
=\bigl[\mathbf m_0+\mathbf m_1\mathbf r'\bigr]F(r'),
\label{eq:affine-texture}
\end{equation}
where $F$ is the shape function of a sphere with radius $R$ and volume
$V_{\mathrm{s}}=4\pi R^3/3$, $\mathbf m_0$ is a constant vector, and
$\mathbf m_1$ is a $3\times3$ coefficient matrix.
For $\mathbf m_1$ we use the unique decomposition
$\mathbf m_1=\zeta\mathbf I_3+\mathbf S+[\boldsymbol\omega]_\times$.
Here $\mathbf S$ is symmetric and traceless,
$[\boldsymbol\omega]_\times$ is antisymmetric, and
$\zeta=\operatorname{Tr}\mathbf m_1/3$, with
$\operatorname{Tr}$ denoting the trace.
For $\psi(\mathbf R)=1$, this decomposition separates the contributions
to the three correlation spectra obtained from
Eq.~\eqref{eq:ABC-sphere}:
\begin{align}
 \Gamma_\perp(q)
 &=\frac{|\mathbf m_0|^2}{3}[\widetilde F(q)]^2
 +\left(\frac{\|\mathbf S\|_{\mathrm F}^2}{10}
 +\frac{|\boldsymbol\omega|^2}{3}\right)[\widetilde F'(q)]^2,
 \nonumber\\
 \Gamma_\parallel(q)
 &=\frac{|\mathbf m_0|^2}{3}[\widetilde F(q)]^2
 +\left(\zeta^2+\frac{2\|\mathbf S\|_{\mathrm F}^2}{15}\right)
 [\widetilde F'(q)]^2,
 \nonumber\\
 \Gamma_\times(q)
 &=\frac23(\mathbf m_0\cdot\boldsymbol\omega)
 \widetilde F(q)\widetilde F'(q).
 \label{eq:affine-spectra}
\end{align}
Here $\widetilde F$ is the unitary Fourier transform of $F$,
$\widetilde F'=d\widetilde F/dq$, and
$\|\mathbf S\|_{\mathrm F}^2=\operatorname{Tr}(\mathbf S^2)$ is the squared Frobenius norm
(SM~\cite{SupplementalMaterial}, Sec.~X).
The term $\zeta\mathbf I_3$ contributes only to $\Gamma_\parallel$.
Both $\mathbf S$ and $\boldsymbol\omega$ contribute to $\Gamma_\perp$,
while $\Gamma_\times$ depends on $\mathbf m_0\cdot\boldsymbol\omega$.
In the spectra~\eqref{eq:affine-spectra}, the five independent components of
$\mathbf S$ enter only through the rotational invariant
$\|\mathbf S\|_{\mathrm F}^2$. After Halpern--Johnson projection, the remaining
dependence on $\mathbf S$ occurs only through the combination
$\|\mathbf S\|_{\mathrm F}^2/10+|\boldsymbol\omega|^2/3$ in
$\Gamma_\perp$. 
For $\widetilde F'(q)\neq0$, the condition
$\Gamma_\perp(q)=\Gamma_\parallel(q)$ is equivalent to
\begin{equation}
10|\boldsymbol\omega|^2-\|\mathbf S\|_{\mathrm F}^2-30\zeta^2=0.
\end{equation}
The $\zeta$ contribution, however, is removed by the
Halpern--Johnson projection and is therefore experimentally inaccessible
to magnetic SANS. Consequently, for $\psi=1$, inferring
$\Gamma_\parallel(q)=\Gamma_\perp(q)$ when first-order spatial terms are
admitted requires additional assumptions that cannot be established
from the SANS observables. Moreover, the contributions proportional to
$\|\mathbf S\|_{\mathrm F}^2$ and $|\boldsymbol\omega|^2$ cannot
generally be separated by SANS within this $\psi=1$ setting, because both have the same
$[\widetilde F'(q)]^2$ dependence in $\Gamma_\perp$. 
This nonseparability also affects the real-space interpretation. The
negative correlations discussed in Ref.~\cite{Adams2024vortex} can, for
$\psi=1$, be produced by a sufficiently strong contribution from
$\mathbf S\neq\mathbf0$ even when $\boldsymbol\omega=\mathbf0$; they
therefore do not uniquely identify circulation.

\begin{figure*}[t]
 \centering
 \includegraphics[width=1.75\columnwidth]{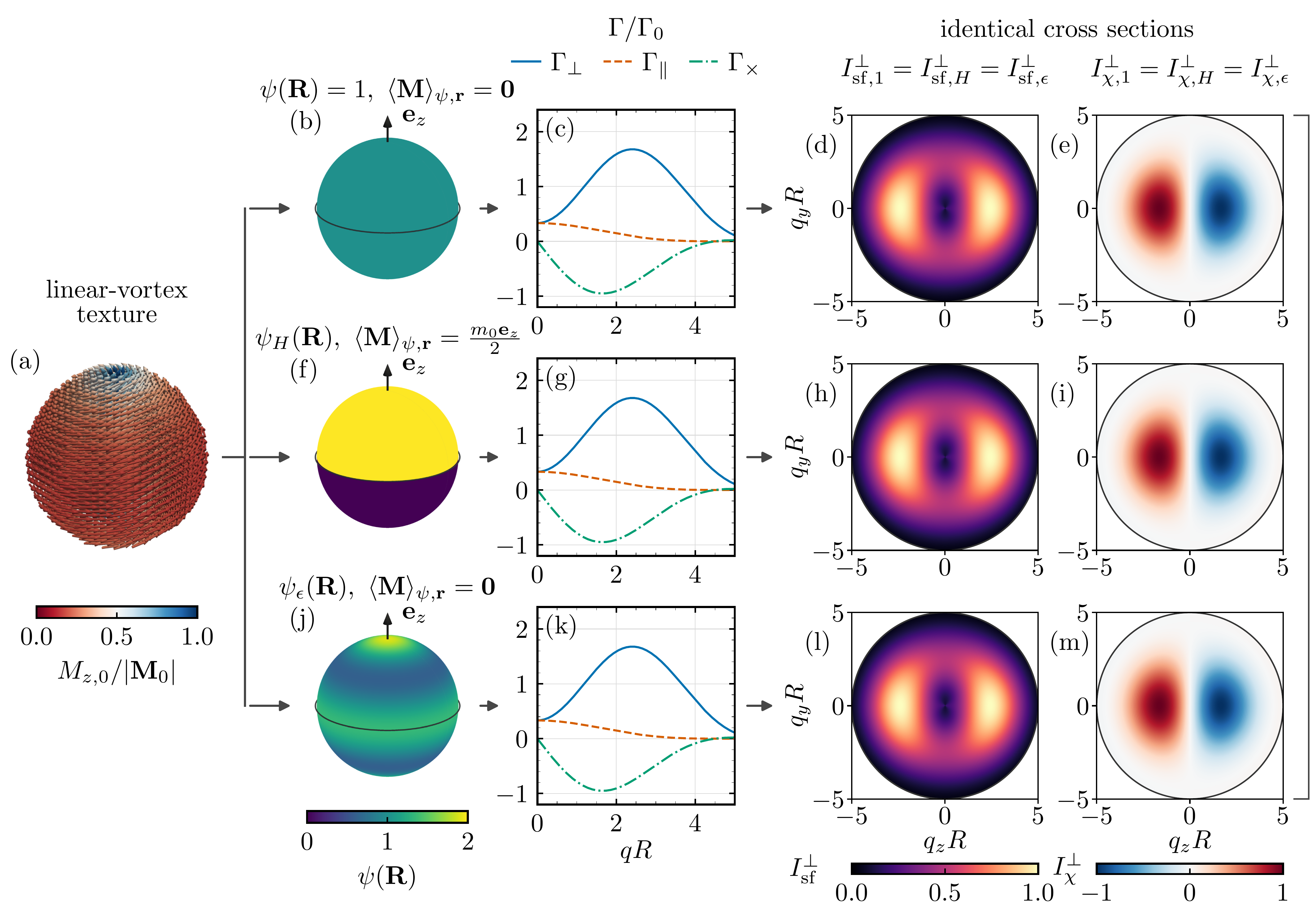}
\caption{Linear-vortex ensembles with identical magnetic scattering.
The reference texture (a), given by Eq.~\eqref{eq:linear-vortex}, has
$m_1R/m_0=7$; arrows show the local magnetization direction and are
colored by $M_{z,0}/|\mathbf M_0|$.
The unit-sphere surfaces show the orientational densities
$\psi(\mathbf R)=1$ (b),
$\psi_H(\mathbf R)=2\mathbf1_{\hat a_z\geq0}$ (f), and
$\psi_\epsilon(\mathbf R)=1+0.9P_4(\hat a_z)$ (j), relative to the
normalized Haar measure $d\mathbf R$.
They depend on $\mathbf R$ only through
$\hat{\mathbf a}=\mathbf R\mathbf e_z'$ and can therefore be displayed
on $\mathbb S^2$; their density per solid angle is $\psi/(4\pi)$.
The headings give the magnetization averaged over particle volume and
orientation ensemble,
$\langle\mathbf M\rangle_{\psi,\mathbf r}
=m_0\langle\hat{\mathbf a}\rangle_\psi$.
All three distributions satisfy
$\langle\hat{\mathbf a}\otimes\hat{\mathbf a}\rangle=\mathbf I_3/3$.
Because the vortex Fourier amplitude is linear in $\hat{\mathbf a}$,
they yield identical
$\langle\widetilde{\boldsymbol\Gamma}\rangle$, spectra (c,g,k),
$I_{\mathrm{sf}}^\perp$ (d,h,l), and
$I_\chi^\perp$ (e,i,m) at every $(q,\theta)$, including absolute
intensity.
The spectra are normalized by
$\Gamma_0=m_0^2|\widetilde F(0)|^2$ and show
$\Gamma_\perp\neq\Gamma_\parallel$ at generic finite $q$.
For $0<qR\leq5$, the detector maps use linear scales normalized by the
common maximum of $I_{\mathrm{sf}}^\perp$ or the common maximum absolute
value of $I_\chi^\perp$; each colorbar applies to all three rows.}
 \label{fig:vortex-inference}
\end{figure*}

{\it Linear-vortex model}---
For this texture, Fig.~\ref{fig:vortex-inference} shows that distinct
orientation distributions $\psi$ yield the same
$\langle\widetilde{\boldsymbol\Gamma}\rangle_\psi$ and
$1+\cos^2\theta$ law,
whereas the spatially and orientationally averaged
magnetization
\begin{align}
\langle \mathbf{M}\rangle_{\psi, \mathbf{r}} 
= \frac{1}{V_{\mathrm{s}}}
\int_{V_{\mathrm{s}}}\int_{\mathrm{SO}(3)} \mathbf{M}(\mathbf{r};\mathbf{R}) \psi(\mathbf{R}) d\mathbf{R} d^3r,
\end{align}
which is measurable by bulk magnetometry, can differ. 

Considering the parameters $\mathbf m_0=m_0\mathbf e_z'$ and
$\mathbf m_1=m_1[\mathbf e_z']_\times$ in Eq.~\eqref{eq:affine-texture}  (i.e., $\zeta=0$, $\mathbf S=\mathbf0$,
$\boldsymbol\omega=m_1\mathbf e_z'$) yields the linear-vortex 
texture (compare to Refs.~\cite{Adams2026Landscape,Adams2024vortex,Adams2026ReducedVortex})
\begin{equation}
 \mathbf M_0(\mathbf r')
 =\bigl[m_0\mathbf e_z'+m_1(\mathbf e_z'\times\mathbf r')\bigr]F(r'),
 \label{eq:linear-vortex}
\end{equation}
where $m_0$ is the axial amplitude, and the magnitude and sign of $m_1$
set the strength and sense of circulation.
Eq.~\eqref{eq:linear-vortex} is the first-order near-axis expansion of the
hyperbolic vortex in Refs.~\cite{Adams2026Landscape,Adams2026ReducedVortex,Adams2026minimal}, 
an approximate micromagnetic result due to the interplay of the exchange, magnetocrystalline anisotropy
 and demagnetizing interactions.
Under a rotation $\mathbf R$, the fixed body-frame axis $\mathbf e_z'$
becomes the laboratory-frame vortex axis
$\hat{\mathbf a}=\mathbf R\mathbf e_z'$.
For fixed $m_0$, $m_1$, and $R$, both the rotated real-space
magnetization $\mathbf M(\mathbf r;\mathbf R)$ and its Fourier transform
$\widetilde{\mathbf M}(\mathbf q;\mathbf R)$ are linear in
$\hat{\mathbf a}$. Consequently, bulk magnetometry probes the first
axis moment through
$\langle\mathbf M\rangle_{\psi,\mathbf r}
=m_0\langle\hat{\mathbf a}\rangle_\psi$, whereas
$\langle\widetilde{\boldsymbol\Gamma}\rangle_\psi$ depends on the
second axis moment
$\langle\hat{\mathbf a}\otimes\hat{\mathbf a}\rangle_\psi$.

We then compare the results produced by the 
uniform distribution $\psi=1$, 
the uniform northern-hemisphere distribution 
$\psi_H =2\mathbf1_{\hat a_z\geq0}$,
and the Legendre modulated distribution 
$\psi_{\epsilon}  = 1 + \epsilon P_4(\mathbf{e}_z\cdot \hat{\mathbf{a}})$,
$0<|\epsilon|<1$.
Here $\mathbf1$ is the indicator function and
$P_4(\xi)=(35\xi^4-30\xi^2+3)/8$.
Direct integration for $\psi_H$ and Legendre orthogonality for
$\psi_\epsilon$ give
\begin{align}
\langle\hat{\mathbf a}\rangle
&=\langle\hat{\mathbf a}\rangle_{\psi_\epsilon}
=\mathbf0,
&
\langle\hat{\mathbf a}\rangle_{\psi_H}
&=\mathbf e_z/2,
\end{align}
and
\begin{align}
\langle\hat{\mathbf a}\otimes\hat{\mathbf a}\rangle
&=
\langle\hat{\mathbf a}\otimes\hat{\mathbf a}\rangle_{\psi_H}
=
\langle\hat{\mathbf a}\otimes\hat{\mathbf a}\rangle_{\psi_\epsilon}
=\mathbf I_3/3.
\label{eq:linear_vortex_secondmoments}
\end{align}
As shown in Fig.~\ref{fig:vortex-inference}, the common second moment in
Eq.~\eqref{eq:linear_vortex_secondmoments} makes the three averaged
correlation tensors
$\langle\widetilde{\boldsymbol\Gamma}\rangle_\psi$
identical at every $\mathbf q$. For this common tensor,
Eq.~\eqref{eq:affine-spectra} gives
$\Gamma_\perp-\Gamma_\parallel
=m_1^2[\widetilde F'(q)]^2/3>0$ at generic finite $q$ for
$m_1\neq0$, while all three ensembles yield the same
$1+\cos^2\theta$ law. Their one-point averages $\langle\mathbf M\rangle_{\psi,\mathbf r}$ are instead
$\mathbf0$, $m_0\mathbf e_z/2$, and $\mathbf0$, respectively.
Thus bulk magnetometry distinguishes $\psi_H$ from the other two
ensembles for $m_0\neq0$, but does not distinguish $\psi=1$ from
$\psi_\epsilon$. Consequently, even the averaged correlation
tensor $\langle\widetilde{\boldsymbol\Gamma}\rangle_\psi$ 
together with bulk magnetometry, i.e., $\langle\mathbf M\rangle_{\psi,\mathbf r}$, does not identify $\psi$
uniquely; this ambiguity is already present before the
Halpern--Johnson projection.

\begin{figure*}[t]
 \centering
 \includegraphics[width=1.75\columnwidth]{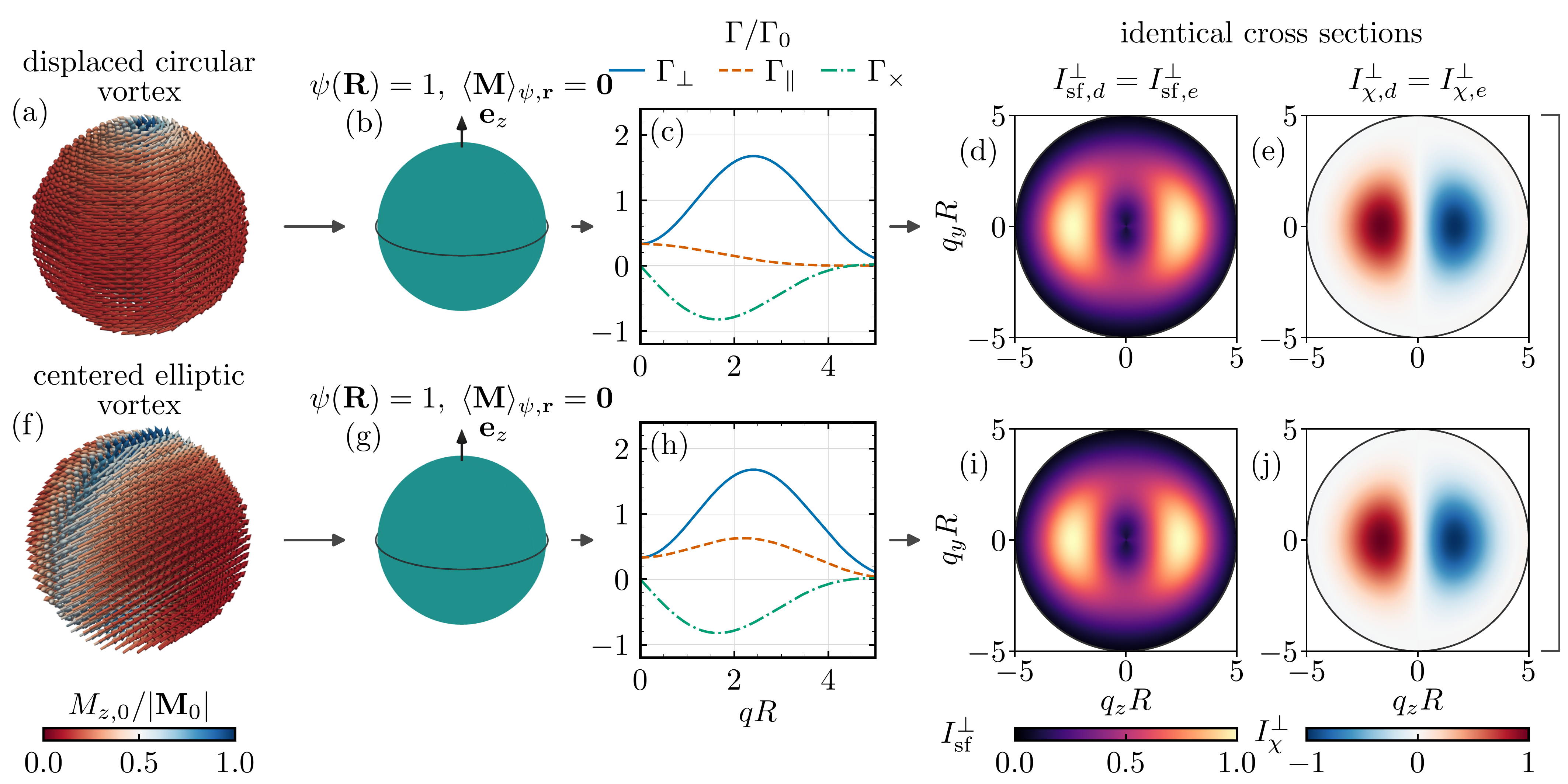}
 \caption{Different affine vortex textures with identical magnetic
 scattering. The displaced circular ($d$) and centered elliptic ($e$)
 vortices, shown in (a) and (f), respectively, are given by
 Eq.~\eqref{eq:affine-vortex-pair}, with $\alpha=\pi/6$ and
 $\kappa R/m=7$. Arrow colors show the axial fraction
 $M_{z,0}/|\mathbf M_0|$ on a common scale from $0$ to $1$.
 Both ensembles have $\psi(\mathbf R)=1$ (b,g) and
 zero mean magnetization. The spectra (c,h), normalized by
 $\Gamma_0=m^2|\widetilde F(0)|^2$, share $\Gamma_\perp$ and
 $\Gamma_\times$ but differ in $\Gamma_\parallel$.
 Both textures have the same $I_{\mathrm{sf}}^\perp$ (d,i) and the same $I_\chi^\perp$ (e,j)
 at every detector point, including absolute intensity; their normalization
 and color scales follow Fig.~\ref{fig:vortex-inference}.
 The colorbars below the detector columns show the normalized intensities
 and apply to both rows.
 The textures have variable local magnitude; their energetic
 stability is not assumed (SM~\cite{SupplementalMaterial}, Sec.~XI).}
 \label{fig:affine-vortex-pair}
\end{figure*}

{\it Distinct textures with identical scattering}---
The preceding construction kept $\mathbf M_0$ fixed and exposed
non-injectivity of orientational averaging. We now fix $\psi=1$ and
construct two reference textures whose averaged correlation tensors
differ only by a longitudinal contribution removed by the
Halpern--Johnson projection (Fig.~\ref{fig:affine-vortex-pair}).
Field-displaced vortex cores and vortex states in elliptically confined
magnets provide broader micromagnetic motivation for the two geometries
\cite{Guslienko2001VortexDisplacement,Buchanan2006VortexEllipses,MetlovMichels2016}.
Here they serve as analytically solvable affine test fields on the same
spherical support:
\begin{align}
 \mathbf M_{0,d}(\mathbf r')
 &=\bigl[m(\sin\alpha\,\mathbf e_x'+\cos\alpha\,\mathbf e_z')
 +\kappa(\mathbf e_z'\times\mathbf r')\bigr]F(r'),
 \nonumber\\
 \mathbf M_{0,e}(\mathbf r')
 &=\bigl[m\mathbf e_z'-a y'\mathbf e_x'+b x'\mathbf e_y'\bigr]F(r'),
 \label{eq:affine-vortex-pair}
\end{align}
where $a,b=\kappa(\cos\alpha\mp\sqrt{5/3}\sin\alpha)$, $m,\kappa>0$,
$0<\alpha<\arctan\sqrt{3/5}$, and $m\sin\alpha<\kappa R$.
Here $m$ is the common magnitude of the constant magnetization,
$\kappa$ sets the scale of the circulating terms, and $\alpha$ is the
angle between the constant magnetization and $\mathbf e_z'$ in the first
texture. The bound on $\alpha$ ensures $a,b>0$, so the transverse field
lines of the second texture satisfy
$b{x'}^2+a{y'}^2=\mathrm{constant}$. Within the stated range, these are a
displaced circular vortex and a centered elliptic vortex, respectively, as shown in
Figs.~\ref{fig:affine-vortex-pair}(a, f). As shown in
Figs.~\ref{fig:affine-vortex-pair}(c, h), Eq.~\eqref{eq:affine-spectra} gives
$\Gamma_{\perp,d}=\Gamma_{\perp,e}$ and
$\Gamma_{\times,d}=\Gamma_{\times,e}\not\equiv0$, whereas
\begin{equation}
 \Gamma_{\parallel,e}-\Gamma_{\parallel,d}
 =\frac{4\kappa^2\sin^2\alpha}{9}[\widetilde F'(q)]^2.
 \label{eq:affine-vortex-pair-difference}
\end{equation}
The averaged tensors therefore differ only in their longitudinal parts.
The Halpern--Johnson projection removes this difference, giving identical
projected tensors and hence identical magnetic cross sections. This is
shown for $I_{\mathrm{sf}}^\perp$ and the nonzero $I_\chi^\perp$ in
Figs.~\ref{fig:affine-vortex-pair}(d, e, i, j).
Both ensembles also have
$\langle\mathbf M\rangle_{\psi,\mathbf r}=\mathbf0$, as indicated in
Figs.~\ref{fig:affine-vortex-pair}(b, g). The reference fields have
different curls in the particle interior, so they are not related by a
magnetization gauge transformation $\mathbf M\mapsto\mathbf M+\nabla\varphi$.

{\it Conclusions}---
The central conclusion of this Letter concerns a general issue in
inverse analysis: agreement between model predictions and observations
establishes that a model is compatible with the data, but need not
uniquely identify its underlying assumptions, because distinct
assumptions can yield identical predictions for the measured
observables under the forward map.
Motivated by polarized-SANS experiments on iron-oxide powders, we
formulate the complete chain of forward mappings for powder-averaged magnetic SANS.
For uniformly distributed texture orientations, our explicit angular
integrals give the three correlation spectra for an arbitrary reference
texture and thereby determine all ideal purely magnetic SANS cross sections.
Resolving this forward description into its individual mappings keeps
explicit where non-injectivity enters and what information is lost at
each stage. In a formulation using only the final SANS cross sections,
the corresponding non-injectivities remain implicit and can therefore
be overlooked in inverse inference. The longitudinal null space of the
Halpern--Johnson projection is one such case: covariance of
$\langle\widetilde{\mathbf G}\rangle$ does not establish covariance of
the full $\langle\widetilde{\boldsymbol\Gamma}\rangle$, because
noncovariant longitudinal contributions can remain invisible
(SM~\cite{SupplementalMaterial}, Sec.~XII\,D).
For the experimental signature discussed in this Letter, these
distinct losses have a direct consequence. An observed
$I_{\mathrm{sf}}^\perp(q,\theta)=f(q)(1+\cos^2\theta)$
establishes neither
$\langle\widetilde{\boldsymbol\Gamma}\rangle_\psi
=\Gamma(q)\mathbf I_3$
nor joint $\mathrm{SO}(3)$ covariance of
$\langle\widetilde{\boldsymbol\Gamma}\rangle_\psi$; even when combined
with a vanishing mean magnetization measured by bulk magnetometry, it
does not uniquely imply $\psi=1$.
Our analysis of the affine test class makes these limits explicit: for
$\psi=1$, equality of $\Gamma_\perp$ and $\Gamma_\parallel$ requires a
specific quadratic relation among the first-order coefficients, and
distinct orientation distributions or magnetization textures can yield
identical magnetic SANS observables because of non-injectivity at
different stages in the forward chain.
Inference within a specified model class remains
possible, but identifying a texture or orientation distribution requires
injectivity within that class and independent justification of its
assumptions.
\newpage

{\it Acknowledgments}---M.P.A.\ thanks Andreas Michels 
for fruitful discussions and proofreading, 
and acknowledges partial support by the European Union 
for the use of \texttt{mammos-entity} (Grant Agreement
No.\ 101135546, MaMMoS) in the supplementary data~\cite{Adams2026SO3SANSData}.  
The views and opinions expressed are, however,
those of the author only and do not necessarily reflect those of the
European Union or the European Health and Digital Executive Agency (HADEA).
Neither the European Union nor the granting authority can be held responsible
for them.

{\it Data availability}---
The source code and numerical data products underlying the figures are
archived on Zenodo as version~v1.5~\cite{Adams2026SO3SANSData}.
The source code is also available in the
\href{https://github.com/AdamsMP92/SO3_covariant_magnetic_SANS/releases/tag/Release-v1.5}{corresponding GitHub release}.
The figures are evaluated directly from the analytical expressions
given in the Letter and Supplemental Material.
The numerical data products underlying the figures were structured
and serialized using the \texttt{mammos-entity} package~\cite{MaMMoSEntity}
from the MaMMoS framework~\cite{Fangohr2026MaMMoS}; the associated
magnetic-materials ontology is described in Ref.~\cite{Hortschitz2026MagMO}.


\bibliography{Ref.bib}

\end{document}